\documentclass[11pt,a4paper]{article}
\pdfoutput=1

\usepackage{lmodern}
\usepackage[T1]{fontenc}
\usepackage[utf8]{inputenc}
\usepackage[margin=3.1cm]{geometry}
\usepackage{amsmath,amssymb,amsthm}
\usepackage{mathtools}
\usepackage[ruled,vlined]{algorithm2e}
\usepackage{booktabs}
\usepackage{tikz}
\usetikzlibrary{shapes.geometric}
\usepackage[expansion=false]{microtype}
\usepackage[hidelinks]{hyperref}
\usepackage{cleveref}
\theoremstyle{plain}
\newtheorem{theorem}{Theorem}[section]
\newtheorem{lemma}[theorem]{Lemma}
\newtheorem{corollary}[theorem]{Corollary}
\newtheorem{proposition}[theorem]{Proposition}
\theoremstyle{definition}
\newtheorem{definition}[theorem]{Definition}
\newtheorem{remark}[theorem]{Remark}
\newtheorem{conjecture}[theorem]{Conjecture}

\newcommand{\Nc}{N}
\newcommand{\word}{\mathcal{W}}

\title{Maximal Clique Enumeration with Delay\\ Depending Only on the Degeneracy}
\author{George Manoussakis\\
\small Universit\'e de Versailles Saint-Quentin-en-Yvelines, LIPARAD, France}
\date{}

\begin{document}
\maketitle

\begin{abstract}
The \emph{degeneracy} $k$ of a graph is the smallest integer such that every
subgraph contains a vertex of degree at most $k$. Manoussakis~\cite{Man19} gave
an algorithm that enumerates all maximal cliques by cutting the graph into $n$
induced subgraphs of at most $k+1$ vertices each and scanning them in turn, and
whose enumeration time depends on $k$ alone. He asked whether its \emph{delay},
the time between two consecutive outputs, is polynomial, and conjectured that it
is $O(\alpha q)$, where $\alpha$ is the number of maximal cliques and $q$ the
maximum clique size.

We answer both questions. The conjecture is correct, and tight up to the cost of
one call to the inner enumerator: for every $k \ge 2$ we construct connected
$k$-degenerate graphs, together with a degeneracy ordering, on which
$\Theta(\alpha q)$ consecutive subgraphs of the scan produce nothing.

The obstruction is nonetheless removable. We prove two inequalities which hold
at every point of the execution and not only at its end: at any moment, the time
spent so far is at most a function of $k$ times the number of cliques already
output. An algorithm with that property can hold its cliques in a queue and
release them at a steady pace without ever running out, by a method of
Uno~\cite{Uno03}, and doing so gives delay $\mathrm{poly}(k)$. The
queue costs $O(\alpha q)$ space, which the algorithm already spends. To our
knowledge this is the first maximal clique enumeration algorithm whose delay is
bounded in the degeneracy alone.
\end{abstract}

\section{Introduction}

Listing the maximal cliques of a graph is among the oldest problems in
enumeration, and remains one of the most studied, largely because maximal
cliques model communities in networks. Two families of algorithms have emerged.
\emph{Worst-case output size} algorithms match the largest possible number of
maximal cliques in the class considered: Tomita et al.~\cite{TTT06} enumerate in
time $O(3^{n/3})$, optimal in general graphs by Moon and Moser~\cite{MM65}, and
Eppstein, L\"offler and Strash~\cite{ELS10} list them in time $O(kn3^{k/3})$ in
a $k$-degenerate graph, where the number of maximal cliques is at most
$(n-k)3^{k/3}$ and that is attained; both the algorithm and the bound are
theirs, and the experimental study of the same algorithm is
in~\cite{ELS13}. \emph{Output-sensitive} algorithms instead bound the
enumeration phase by the number $\alpha$ of maximal cliques actually present,
outputting with a delay polynomial in the parameters of the graph:
Johnson et al.~\cite{JYP88}, Tsukiyama et al.~\cite{TIAS77}, Chiba and
Nishizeki~\cite{CN85}, Makino and Uno~\cite{MU04} and Conte et al.~\cite{CGMV16}
all belong here.

Every bound in that second family carries $n$ or $m$ in its enumeration term.
The algorithm of~\cite{Man17,Man19}, which we recall in \Cref{sec:prelim}, is the
exception: it decomposes $G$ into $n$ induced subgraphs of at most $k+1$
vertices each, runs any output-sensitive algorithm inside them, and filters the
cliques that are maximal in a subgraph but not in $G$. Its enumeration time is
$\alpha\,O(f(k+1)q)$ where $f$ is the enumeration time of the chosen inner
algorithm and $q$ the maximum clique size; since every parameter of a
$(k+1)$-vertex graph is bounded by a
function of $k$, the enumeration phase depends on the degeneracy alone.

\begin{table}[t]
\centering
\footnotesize
\begin{tabular}{@{}lllll@{}}
\toprule
Algorithm & Setup & Delay & Space & Delay in \\
\midrule
Bron--Kerbosch~\cite{BK73}          & $O(m)$          & unbounded                     & $O(n+q\Delta)$   & --- \\
Tomita et al.~\cite{TTT06}          & $O(m)$          & $\Omega(n^3)$                 & $O(n+q\Delta)$   & --- \\
Eppstein et al.~\cite{ELS13}        & $O(m)$          & $\Omega(3^{n/6})$             & $O(n+k\Delta)$   & --- \\
Johnson et al.~\cite{JYP88}         & $O(mn)$         & $O(mn)$                       & $O(\alpha n)$    & $n$, $m$ \\
Tsukiyama et al.~\cite{TIAS77}      & $O(n^2)$        & $O\bigl((n^2-m)n\bigr)$       & $O(n^2)$         & $n$, $m$ \\
Chiba--Nishizeki~\cite{CN85}        & $O(m)$          & $O(mk)$                       & $O(m)$           & $m$, $k$ \\
Makino--Uno~\cite{MU04}             & $O(mn)$         & $O(\Delta^4)$                 & $O(m)$           & $\Delta$ \\
Chang et al.~\cite{CYQ13}           & $O(m)$          & $O(\Delta h^3)$               & $O(m)$           & $\Delta$, $h$ \\
Makino--Uno~\cite{MU04}$^\ast$      & $O(n^2)$        & $O(n^{2.37})$                 & $O(n^2)$         & $n$ \\
Comin--Rizzi~\cite{CR18}$^\ast$     & $O(n^{5.37})$   & $O(n^{2.09})$                 & $O(n^{4.27})$    & $n$ \\
Conte et al.~\cite{CGMV16}          & $\widetilde{O}(m)$ & $\widetilde{O}\bigl(qk(\Delta+qk)\bigr)$ & $O(q)$ & $q$, $k$, $\Delta$ \\
Conte et al.~\cite{CGMV16}          & $\widetilde{O}(m)$ & $\widetilde{O}\bigl(\min\{mk,\,qk\Delta\}\bigr)$ & $O(k)$ & $m$, $q$, $k$, $\Delta$ \\
\cite{Man19} via~\cite{CS26}        & $O(n+m)$        & $O\bigl(\Lambda(k)\log\alpha\bigr)$ & $O(\alpha q\log\alpha)$ & $k$, $\alpha$ \\
\midrule
\textbf{This paper} (\Cref{cor:poly}) & $O(n+m)$      & $O(k^{3.37})$                 & $O(\alpha q)$    & $k$ \\
\bottomrule
\end{tabular}
\caption{Bounds for maximal clique enumeration. Rows 1--12 are
\cite[Table 1]{CGMV16}, reproduced with $d$ written $k$, and their setup column
with them; $q-1 \le k \le h \le \Delta \le n-1$, with $n-1 \le m$ and
$k = O(\sqrt m)$ when $G$ is connected, and each inequality can be arbitrarily
loose. Our own two rows count reading the graph, which is why their setup is
$O(n+m)$. Rows marked $^\ast$ use fast matrix multiplication, and an $\Omega$ in
the delay column means there is a family of graphs on which the algorithm has
that delay. Row 13 is what the geometric regularisation of Capelli and
Strozecki~\cite{CS26} yields applied to Algorithm~1 of~\cite{Man19}, with
$\Lambda$ as in \Cref{sec:delay}; applied instead to Algorithm~2
of~\cite{Man19} it uses far less space but its delay acquires a factor $\Delta$,
as discussed in \Cref{sec:space}. Only the last row is bounded by a function of
the degeneracy alone.}\label{tab:delay}
\end{table}

Enumeration time is not delay, however. \Cref{tab:delay} collects the delays of
the algorithms above, and every one of them carries $n$, $m$, or a parameter
that is not bounded in terms of $k$. The closest in spirit is Makino and Uno's
$O(\Delta^4)$, which does depend on a single parameter, but $\Delta$ can be as
large as $n-1$ in a graph of degeneracy~$1$.

The decomposition of~\cite{Man17,Man19} is no exception. Its enumeration time
depends on the degeneracy alone, but it is not known to have polynomial delay at
all, and~\cite[\S6]{Man19} raises the point explicitly:
\begin{quote}
``We were not able to prove that it has polynomial time delay. Our intuition is
that in its current state, our algorithm has time delay $O(\alpha q)$. Thus, we
first ask whether this is true or not and if yes, if there is a way to modify
our approach as to get a polynomial time delay.''
\end{quote}

\subparagraph*{Contributions.}
We answer both questions.

\begin{itemize}
\item Call a subgraph of the decomposition \emph{barren} if the algorithm
  outputs no clique while processing it, and \emph{productive} otherwise.
  \Cref{thm:lower} gives, for every $k\ge 2$, an infinite family of connected
  $k$-degenerate graphs, each with a degeneracy ordering along which
  $\Theta(n) = \Theta(\alpha q)$ consecutive subgraphs are barren, strictly
  between two outputs. The conjectured $O(\alpha q)$ delay is thus correct, and
  attained.
\item \Cref{thm:charging} (prefix charging) states that along \emph{any}
  degeneracy ordering, every \emph{prefix} $G_1,\dots,G_t$ of the scan satisfies
  $\#\{\text{barren}\} \le k \cdot \#\{\text{productive}\}$, where both counts
  range over $G_1,\dots,G_t$ only and not over the whole execution. The proof is as follows: each barren subgraph is
  charged to a productive one earlier in the scan, and each of those receives at
  most $k$ charges, since a vertex has at most $k$ neighbours after it in a
  degeneracy ordering.
\item \Cref{lem:prefix5} shows that the counting bound
  $\sum_j \alpha_j \le \alpha q$ of~\cite[Lemma 5]{Man19}, where $\alpha_j$ is
  the number of maximal cliques of the $j$-th subgraph, localises to every
  prefix in the same way.
\item \Cref{prop:lookup} concerns the test by which the algorithm rejects the
  cliques that are not maximal in $G$. This test searches a tree shared by all
  the subgraphs, in which a node may a priori have $n$ children. We show that
  the degeneracy bounds the number of children of every node except the root, so
  the test can be implemented deterministically, in time polynomial in $k$ and
  independent of $n$.
\item \Cref{thm:delay} combines these results. Cut the execution into \emph{steps},
  each of them either the setup of one subgraph or the production of one clique
  of one subgraph, and let $D(k)$ be the longest a single step can take. The two
  inequalities together say that after any number of steps, the number of
  cliques already found is at least that number of steps divided by $O(k)$, up to
  one step. The
  algorithm may therefore keep its cliques in a queue and hand out one every
  $O(k)$ steps: the queue always has one ready when the time comes to hand it
  out. Two consecutive outputs are then $O(k)$ steps apart at worst, a delay of
  $O(k)\,D(k)$. It matters that a
  clique may be handed out in the
  middle of a subgraph and not only once a subgraph is finished, since a single
  subgraph may produce $3^{(k+1)/3}$ cliques. \Cref{cor:poly} takes the
  algorithm of~\cite{MU04} as the inner one, for which $D(k)$ is polynomial in
  $k$, and obtains delay $\mathrm{poly}(k)$.
\item \Cref{sec:space} observes that the buffer costs $O(\alpha q)$ space, which
  the algorithm of~\cite{Man19} already spends on its suffix structure, but which
  the $O(\mathrm{poly}(k))$-space variant of the same paper cannot afford.
\end{itemize}

The buffering step, isolated as \Cref{prop:queue}, is Uno's output queue
method~\cite{Uno03} and we claim no novelty for it. That method works only if
the algorithm is never in arrears: at every instant it must already have
produced enough cliques to pay for the work it has done so far. A recursive
enumeration gets this for free from its recursion tree, but the algorithm
of~\cite{Man19} is a flat left-to-right scan with no such structure, so for it
the property has to be proved. \Cref{thm:charging} and \Cref{lem:prefix5} prove
it, and \Cref{thm:lower} shows the proof cannot be skipped: without buffering
the delay really is $\Theta(\alpha q)$ per unit of inner cost.

\subparagraph*{Why not a generic conversion.}
Capelli and Strozecki~\cite{CS26} turn an amortized delay $p$ into a worst-case
delay $O(p\log N)$, where $N$ is the number of solutions. Applied to either
algorithm of~\cite{Man19} the result still carries a factor $\log\alpha$, and
$\alpha \ge n/(k+1)$ always, so neither is bounded in the degeneracy alone;
\Cref{sec:space} gives the two bounds. What \Cref{thm:delay} adds is that for
Algorithm~1 the logarithmic factor can be removed altogether, at the price of
$O(\alpha q)$ space.

\subparagraph*{Organization.}
The paper is organized as follows. \Cref{sec:prelim} fixes the notation, recalls
the decomposition of~\cite{Man19} together with the algorithm built on it and
the results of that paper we use, and shows that its rejection test can be
implemented deterministically. \Cref{sec:lower} constructs the family
$G_{r,k}$ and proves that the delay of the algorithm as stated is
$\Theta(\alpha q)$. \Cref{sec:charging} then proves the two prefix
inequalities. \Cref{sec:delay} first recalls the output queue method, then uses
the two inequalities to apply it, and obtains a delay polynomial in the
degeneracy. \Cref{sec:space} discusses the space the
buffer costs. \Cref{sec:conclusion} concludes with the questions we leave open.

\section{Preliminaries}\label{sec:prelim}

Graphs are finite, simple and undirected, with $n$ vertices and $m$ edges. For
$x \in V$ we write $\Nc(x)$ for its neighbourhood and $\Nc[x] = \Nc(x)\cup\{x\}$.
For $X \subseteq V$, $G[X]$ is the subgraph induced by $X$.

A graph is \emph{$k$-degenerate} if $k$ is the smallest integer for which there
is an ordering $v_1,\dots,v_n$ of its vertices with
$|\Nc(v_i)\cap V_i| \le k$ for all $i$, where $V_i = \{v_i,\dots,v_n\}$. Such an
ordering is a \emph{degeneracy ordering}; we write $\sigma$ for it. By definition, note that $\max_i |\Nc(v_i)\cap V_i| = k$. We abbreviate
$d_i = |\Nc(v_i)\cap V_i|$. A degeneracy ordering is computable in time $O(m)$
by repeatedly removing a vertex of minimum degree~\cite{BZ03}.

\begin{definition}[\cite{Man19}]\label{def:Gi}
For $i \in [n]$, $G_i = G\bigl[\Nc[v_i]\cap V_i\bigr]$.
\end{definition}

Thus $|V(G_i)| = d_i + 1 \le k+1$, and $v_i$ is adjacent to every other vertex of
$G_i$, so every maximal clique of $G_i$ contains $v_i$. We write $\alpha$ for the
number of maximal cliques of $G$, $\alpha_i$ for the number of maximal cliques of
$G_i$, and $q$ for the maximum clique size; note $q \le k+1$. Given a clique $K$, we denote by
$\word(K)$ the word obtained by listing the vertices of $K$ in the order
$\sigma$.

We recall below the results of~\cite{Man19} that we use. 

\begin{lemma}[{\cite[Lemma 2]{Man19}}]\label{lem:rejection}
Let $K$ be a maximal clique of some $G_i$. Then $K$ is not a maximal clique of
$G$ if and only if there is a maximal clique $C$ of $G$ which is an induced
subgraph of some $G_j$ with $j < i$ and such that $K$ is a strict induced
subgraph of $C$.
\end{lemma}

\begin{lemma}[{\cite[Lemma 3]{Man19}}]\label{lem:unique}
A clique which is maximal in some $G_i$ is maximal in no $G_j$ with $j \ne i$.
\end{lemma}

\begin{lemma}[{\cite[Lemma 4]{Man19}}]\label{lem:exactlyone}
Every maximal clique of $G$ is a subgraph of exactly one $G_i$.
\end{lemma}

\begin{lemma}[{\cite[Corollary 2]{Man19}}]\label{lem:suffix}
If $K$ is maximal in $G_i$ but not in $G$, and $C$ is as in
\Cref{lem:rejection}, then $\word(K)$ is a proper suffix of $\word(C)$.
\end{lemma}

\begin{lemma}[{\cite[Lemma 5]{Man19}}]\label{lem:five}
$\sum_{j=1}^{n} \alpha_j \le \alpha q$.
\end{lemma}

\subparagraph*{The algorithm.}
Algorithm~\ref{alg:one} is Algorithm~1 of~\cite{Man19}. It processes
$G_1,\dots,G_n$ in order; for each it enumerates the maximal cliques with a
chosen algorithm $\mathcal{A}$, and rejects those found in a generalized suffix
tree $T$ holding the proper suffixes of the words of the cliques found so far.
By \Cref{lem:rejection,lem:suffix} the rejected cliques are exactly those
maximal in $G_i$ but not in $G$, and by \Cref{lem:exactlyone} every maximal
clique of $G$ is found exactly once~\cite[Theorem 1]{Man19}.

\begin{algorithm}[t]
\caption{\cite[Algorithm 1]{Man19}}\label{alg:one}
\KwData{A graph $G$.}
\KwResult{All the maximal cliques of $G$.}
Compute $k$, the degeneracy ordering $\sigma$, and the degenerate adjacency
lists of $G$\;
Initialise $T$, an empty generalized suffix tree\;
\For{$i = 1$ \KwTo $n$}{
  Compute all maximal cliques of $G_i$ with $\mathcal{A}$\;
  \ForEach{maximal clique $K$ of $G_i$}{
    Order the vertices of $K$ following $\sigma$\;
    \eIf{$\word(K)$ matches in $T$}{
      Reject $K$\;
    }{
      Insert the proper suffixes of $\word(K)$ into $T$\;
      Output $K$\;
    }
  }
}
\end{algorithm}

\subparagraph*{Lookups in $T$.}
The tree $T$ is global, so its alphabet is the whole vertex set and a node may
in principle have $n$ children. That would put a factor $\log n$ in the cost of
every lookup, or force hashing and a bound that holds only in expectation.
Neither is necessary: the degeneracy bounds the branching of $T$ everywhere
except at its root. The root is the exception because its children are the first
vertices of the stored suffixes, and nothing requires those to share a
neighbour. For instance, if $G$ is a disjoint union of triangles, then two
vertices of each triangle begin a stored suffix, and the root has $2n/3$
children while $k = 2$.

Observe that searching $\word(K)$ from the root of $T$ is indeed the right
test, although the search only tells whether $\word(K)$ is the beginning of a
stored suffix. Let $K$ be maximal in $G_i$ and suppose that $\word(K)$ is the
beginning of a stored suffix, with vertex set $S$. Then $S$ is a clique which
contains $K$, and its first vertex is $v_i$, so $S \subseteq V(G_i)$. By
maximality of $K$ in $G_i$ we get $S = K$. Thus $\word(K)$ is itself a proper
suffix of the word of an emitted clique, and $K$ is not maximal in $G$. The
converse is \Cref{lem:rejection,lem:suffix}.

\begin{proposition}\label{prop:lookup}
Every node of $T$ other than the root has at most $k$ children. Consequently $T$
can be implemented in $O(\alpha q)$ space, beyond the $O(n+m)$ the graph itself
occupies, so that the work Algorithm~\ref{alg:one} does in $T$ while processing
one maximal clique is $O(q^2\log(k+1))$ in the worst case.
\end{proposition}

\begin{proof}
Consider first the strings involved. Every string stored in $T$ is a proper
suffix of $\word(C)$ for a maximal clique $C$ of $G$ emitted earlier. Let $u$ be
its first vertex. The remaining vertices lie in $C$, so they are adjacent to
$u$, and they follow $u$ in $\word(C)$, so they follow $u$ in $\sigma$. They
therefore lie in $\Nc(u)\cap V_u$, a set of $d_u \le k$ vertices. Every string
searched in $T$ is $\word(K)$ for some $K$ maximal in $G_i$; its first vertex is
$v_i$, since $K \subseteq V_i$ and $v_i \in K$, and the rest of $K$ lies in
$\Nc(v_i)\cap V_i$, again at most $k$ vertices.

A node of $T$ at depth at least one is reached by a string beginning with some
$u$, and its children are labelled by vertices that follow that string in a
stored suffix, hence by vertices of $\Nc(u)\cap V_u$. There are at most $k$ of
them, which is the first claim.

For the implementation, we store $T$ as a compacted tree, that is, a tree in
which a path without branching is a single edge. The label of an edge is not
copied but given by a pointer into the word of an emitted clique. Each stored
suffix then creates a constant number of nodes. An emitted clique has at most
$q-1$ proper suffixes, so $T$ has $O(\alpha q)$ nodes, and the words themselves
also take $O(\alpha q)$ space.

The children of the root are stored in an array indexed by $V$, with one entry
per vertex, so the first vertex of a string is followed in constant time. This
array fits in the vertex records of the graph, which the algorithm stores
anyway. The children of every other node are stored in a balanced search tree,
ordered by the rank in $\sigma$ of the first vertex of their edge. There are at
most $k$ of them, so finding or inserting a child takes $O(\log(k+1))$ time, and
the space is linear in the number of children.

Following a string of length at most $q$ thus takes $O(q\log(k+1))$ time: at most
$q$ children have to be found, and at most $q$ vertices are compared along the
edges. Processing one maximal clique searches one string and inserts at most
$q-1$ suffixes, which gives $O(q^2\log(k+1))$ in total.
\end{proof}

Every bound below is therefore deterministic and worst case.

\subparagraph*{Cost of one subgraph.}
Let $s_{\mathcal{A}}(N)$ and $f_{\mathcal{A}}(N)$ denote the setup time of
$\mathcal{A}$ and its enumeration time per maximal clique, on a graph with $N$
vertices. We count in the setup time the construction of $G_i$ from the
degenerate adjacency lists, which takes $O(k^2)$ time. Since $G_i$ has at most
$k+1$ vertices, the time Algorithm~\ref{alg:one} spends on $G_i$ is at most
\begin{equation}\label{eq:cost}
  t_i \;\le\; s_{\mathcal{A}}(k+1) \;+\; \alpha_i\bigl(f_{\mathcal{A}}(k+1) + c\,q^2\log(k+1)\bigr)
\end{equation}
for some constant $c$. The term $q^2\log(k+1)$ covers the ordering of $K$ and,
by \Cref{prop:lookup}, its work in $T$. By Moon--Moser~\cite{MM65},
$\alpha_i \le 3^{(k+1)/3}$, so $t_i \le W(k)$ for a function $W$ of $k$ alone.
Thus $W(k)$ bounds the cost of processing one whole subgraph.

\subparagraph*{Barren subgraphs and delay.}
\begin{definition}\label{def:barren}
$G_i$ is \emph{productive} if Algorithm~\ref{alg:one} outputs at least one
clique while processing it, and \emph{barren} otherwise. A \emph{barren run} is
a maximal set of consecutive indices whose subgraphs are all barren.
\end{definition}

\begin{definition}\label{def:delay}
The \emph{delay} of an enumeration algorithm is the maximum time between two
consecutive outputs, and between the end of the preprocessing and the first
output. It does not include the time between the last output and termination.
\end{definition}

The preprocessing consists in reading the graph and computing the degeneracy
ordering and the degenerate adjacency lists, in time $O(n+m)$~\cite{BZ03}. The
setups of $\mathcal{A}$ on the subgraphs $G_i$ are not part of it. They are
counted in the enumeration phase, and hence in the delay.

\begin{remark}\label{rem:convention}
\Cref{def:delay} follows the convention of the graph enumeration literature, in
which a setup phase is accounted separately and the delay is measured over the
enumeration phase; it is the convention of~\cite{MU04,CGMV16} among others.
Under the parameterized-enumeration definition of~\cite{CKPSV19,CMMSV17}, which
counts the time to the first output from the \emph{start} of the computation, a
delay bounded by a function of $k$ alone is impossible for trivial reasons,
since the input cannot even be read in that time. The statement proved here is
therefore of the shape ``$O(n+m)$ preprocessing, then
delay $\mathrm{poly}(k)$'', which is the shape of Segoufin's class
$\mathsf{CONSTANT\text{-}DELAY}_{lin}$~\cite{Seg13}, where constant means
independent of the input size while allowed to depend on the parameter.
\end{remark}

\begin{remark}\label{rem:last}
Some authors also count in the delay the time between the last output and
termination. We do not, because this makes the lower bound of \Cref{sec:lower}
harder to obtain: a long sequence of barren subgraphs at the very end of the
execution does not count, and we have to construct one which lies between two
outputs. Our results hold with both conventions. The lower bound remains valid,
since counting more time can only increase the delay, and for the upper bound
the time after the last output is bounded explicitly in \Cref{prop:queue}.
\end{remark}

\begin{remark}\label{rem:first}
$G_1$ is always productive. Indeed a barren $G_j$ requires, by
\Cref{lem:rejection}, a maximal clique of $G$ contained in some $G_l$ with
$l < j$, which is impossible for $j = 1$.
\end{remark}

\section{The delay of the algorithm as stated}\label{sec:lower}

We first show that no bound in $k$ alone is possible for
Algorithm~\ref{alg:one} as written, and that the intuition
of~\cite[\S6]{Man19} is exactly right.

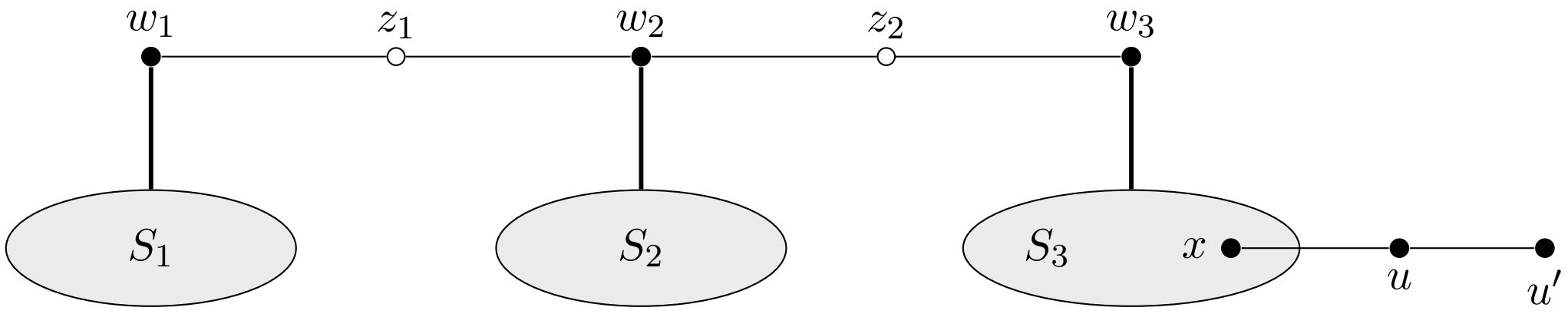
\begin{figure}[t]
\centering
\begin{tikzpicture}[
  x=1.32cm, y=1.32cm,
  rt/.style={circle, fill=black, inner sep=1.7pt},
  lk/.style={circle, draw, fill=white, inner sep=1.5pt},
  blob/.style={draw, fill=black!8, ellipse,
               minimum width=25mm, minimum height=10mm, inner sep=0pt},
  full/.style={line width=1.1pt},
]
\node[rt, label={[inner sep=2pt]above:$w_1$}] (w1) at (0,0)   {};
\node[lk, label={[inner sep=2pt]above:$z_1$}] (z1) at (1.6,0) {};
\node[rt, label={[inner sep=2pt]above:$w_2$}] (w2) at (3.2,0) {};
\node[lk, label={[inner sep=2pt]above:$z_2$}] (z2) at (4.8,0) {};
\node[rt, label={[inner sep=2pt]above:$w_3$}] (w3) at (6.4,0) {};
\draw (w1) -- (z1) -- (w2) -- (z2) -- (w3);

\node[blob] (S1) at (0,-1.25)   {$S_1$};
\node[blob] (S2) at (3.2,-1.25) {$S_2$};
\node[blob, minimum width=29mm] (S3) at (6.4,-1.25) {};
\node at (5.85,-1.25) {$S_3$};
\draw[full] (w1) -- (S1);
\draw[full] (w2) -- (S2);
\draw[full] (w3) -- (S3);

\node[rt, label={[inner sep=3pt]left:$x$}]    (x)  at (7.05,-1.25) {};
\node[rt, label={[inner sep=2.5pt]below:$u$}] (u)  at (8.15,-1.25) {};
\node[rt, label={[inner sep=2.5pt]below:$u'$}](up) at (9.10,-1.25) {};
\draw (x) -- (u) -- (up);
\end{tikzpicture}
\caption{The graph $G_{r,k}$ of \Cref{def:family} for $r = 3$. Each shaded set
$S_j$ consists of $k$ vertices and induces a clique, and the thick line means
that the root $w_j$ is adjacent to every vertex of $S_j$; so
$\{w_j\}\cup S_j$ is a clique on $k+1$ vertices, and these are the only edges
inside a group. The links $z_1,z_2$ join consecutive roots, and the tail
$x - u - u'$ hangs off the distinguished vertex $x \in S_r$. In the ordering
$\sigma$ of \Cref{thm:lower} the links come first, then the roots, then the
sets $S_1,\dots,S_r$ with $x$ last, then $u$ and $u'$. Every vertex of the
shaded region except $x$ is barren, because its root has already been processed
and is adjacent to all of it; that is a barren run of length
$rk-1$.}\label{fig:family}
\end{figure}

\begin{definition}[the family $G_{r,k}$]\label{def:family}
Let $k \ge 2$ and $r \ge 1$. The vertex set of $G_{r,k}$ consists of three
kinds of vertices.
\begin{itemize}
  \item \emph{Groups.} For each $j \in [r]$ there is a \emph{root} $w_j$ and a
    set $S_j$ of $k$ further vertices. The $r$ sets $\{w_j\} \cup S_j$ are
    pairwise disjoint, and each induces a clique on $k+1$ vertices.
  \item \emph{Links.} For each $j \in [r-1]$ there is a vertex $z_j$ adjacent
    to $w_j$ and to $w_{j+1}$, and to nothing else.
  \item \emph{Tail.} There are two vertices $u$ and $u'$. Fix a vertex
    $x \in S_r$. Then $u$ is adjacent to $x$ and to $u'$, and $u'$ is adjacent
    to $u$ only.
\end{itemize}
There are no edges other than those listed, so distinct groups are joined only
through the links. The resulting graph is connected and has
\[
  n \;=\; r(k+1) \;+\; (r-1) \;+\; 2 \;=\; r(k+2)+1
\]
vertices. \Cref{fig:family} shows the case $r = 3$.
\end{definition}

\begin{theorem}\label{thm:lower}
Let $k \ge 2$, let $r \ge 1$, and let $G_{r,k}$ be the graph of
\Cref{def:family}. Then $G_{r,k}$ is $k$-degenerate, it has $\alpha = 3r$
maximal cliques and maximum clique size $q = k+1$, and it admits a degeneracy
ordering $\sigma$ with the following property. In the execution of
Algorithm~\ref{alg:one} on $G_{r,k}$ with $\sigma$ there are $rk-1$ consecutive
barren subgraphs, and they lie strictly between two outputs. Since
$rk-1 = \Theta(n)$ and $\alpha q = \Theta(rk)$, that run has length
$\Theta(n) = \Theta(\alpha q)$.
\end{theorem}

\begin{proof}
\emph{Degeneracy.} Each $z_j$ has degree $2 \le k$, and $u,u'$ have degree at
most $2 \le k$; after deleting them the graph is a disjoint union of cliques on
$k+1$ vertices, which is $k$-degenerate and contains $K_{k+1}$. Hence $G_{r,k}$
is $k$-degenerate.

\emph{The ordering.} Let
\[
  \sigma \;=\; z_1,\dots,z_{r-1},\; w_1,\dots,w_r,\; S_1,\dots,S_r,\; u,\, u',
\]
the vertices inside each $S_j$ taken in any order except that $x$ is placed last
within $S_r$, hence last among all the $S_j$. We check that $\sigma$ is a
degeneracy ordering. For a link vertex, $|\Nc(z_j) \cap V_{z_j}| = 2$, since
both its neighbours are roots and all roots follow all link vertices. For a
root, $\Nc(w_j) \cap V_{w_j} = S_j$, of size exactly $k$, since $z_{j-1}$ and
$z_j$ precede it. For $y \in S_j \setminus \{x\}$, $\Nc(y) \cap V_y \subseteq
S_j \setminus \{y\}$, of size at most $k-1$, since $w_j$ precedes $y$. For $x$
itself, every other vertex of $S_r$ and $w_r$ precede it, so
$\Nc(x)\cap V_x = \{u\}$. Finally $\Nc(u)\cap V_u = \{u'\}$ and
$\Nc(u')\cap V_{u'} = \emptyset$. The maximum is thus exactly $k$, attained at
the roots, which equals the degeneracy, so $\sigma$ is a degeneracy ordering.

\emph{Maximal cliques.} The maximal cliques of $G_{r,k}$ are the $r$ cliques
$\{w_j\} \cup S_j$; the $2(r-1)$ edges $\{z_j,w_j\}$ and $\{z_j,w_{j+1}\}$,
maximal because $w_j$ and $w_{j+1}$ are non-adjacent; and the two edges
$\{x,u\}$ and $\{u,u'\}$, maximal because $u$ and $u'$ have no neighbour in
common with $x$ or with each other. Hence $\alpha = r + 2(r-1) + 2 = 3r$ and
$q = k+1$.

\emph{Execution.} For a link vertex, $G_{z_j} = G[\{z_j,w_j,w_{j+1}\}]$ is a
path and its two maximal cliques are the edges above, both maximal in $G$; so
each $G_{z_j}$ is productive. For a root, $G_{w_j} = G[\{w_j\}\cup S_j]$ is the
whole $(k+1)$-clique, maximal in $G$; so each $G_{w_j}$ is productive. Let now
$y \in S_j \setminus \{x\}$. Then $\Nc[y] \cap V_y \subseteq S_j$, so every
maximal clique $K$ of $G_y$ satisfies $K \subseteq S_j$. Since $w_j$ is adjacent
to every vertex of $S_j$ and $w_j \notin K$, the set $K \cup \{w_j\}$ is a
clique strictly containing $K$, so $K$ is not maximal in $G$ and is rejected.
This holds for every such $y$, including the first vertex of $S_j$ in $\sigma$,
because even $S_j$ itself is dominated by $w_j$. There are $rk-1$ such
vertices, and they are consecutive in $\sigma$. Finally
$G_x = G[\{x,u\}]$ emits $\{x,u\}$ and $G_u = G[\{u,u'\}]$ emits $\{u,u'\}$, so
the run of $rk-1$ barren subgraphs is preceded by the output of $G_{w_r}$ and
followed by the output of $G_x$.
\end{proof}

\begin{remark}\label{rem:tail}
The two extra vertices are not decoration. Without them the barren run is the
\emph{suffix} of the execution: the last output comes from $G_{w_r}$ and nothing
follows. \Cref{def:delay} does not count the time between the last output and
termination, so such a run would be a termination tail rather than an interval
between two outputs; it would contribute nothing to the delay, and
\Cref{cor:lower} would not follow. A disjoint
edge appended at the end of $\sigma$ would also do, but it disconnects the
graph, and a single pendant vertex placed last is itself barren, since its only
clique is dominated by its neighbour, so it lengthens the tail instead of
ending it. A path of length two attached to the last vertex of $S_r$ is the
smallest repair that preserves connectivity, the degeneracy, and the validity of
$\sigma$.
\end{remark}

\begin{corollary}\label{cor:lower}
The delay of Algorithm~\ref{alg:one} is not bounded by any function of the
degeneracy. On the family of \Cref{thm:lower} it is
$\Omega(n) = \Omega(\alpha q)$ subgraph processings, and since the delay is at
most the total enumeration time $\alpha\,O(f_{\mathcal{A}}(k+1)q)$
of~\cite[Theorem 2]{Man19}, the conjecture of~\cite[\S6]{Man19} that the delay
is $O(\alpha q)$ is correct and tight up to the factor $f_{\mathcal{A}}(k+1)$.
\end{corollary}

\begin{proof}
By \Cref{thm:lower} the run of $rk-1$ barren subgraphs lies strictly between two
outputs, during which no output occurs, and each subgraph costs $\Omega(1)$,
since the algorithm at least constructs it and runs $\mathcal{A}$ on it.
With $\alpha = 3r$ and $q = k+1$ we get
$(rk-1)/(\alpha q) \to k/(3(k+1)) \ge 2/9$ for $k \ge 2$.
\end{proof}

\begin{remark}
The construction requires the adversary to choose the degeneracy ordering, which
the statement of~\cite{Man19} permits: a graph has many degeneracy orderings and
no particular one is prescribed. The smallest-degree-first ordering
of~\cite{BZ03} does not produce $\sigma$: once $w_j$ is deleted, the $k$
vertices of $S_j$ all have degree $k-1$, which is then the minimum degree in
what remains of the graph, so the peeling continues inside that group until it
is consumed and the run is cut to $k$. Whether the barren runs of the
smallest-degree-first ordering are bounded by a function of $k$ is open; we
return to it in \Cref{sec:conclusion}. The results of the next two sections make
the question unnecessary for the purpose of bounding the delay.
\end{remark}

\section{Prefix charging}\label{sec:charging}

Throughout this section $\sigma$ is an arbitrary degeneracy ordering. For
$t \in [n]$, the \emph{prefix} of length $t$ is the initial segment
$G_1,\dots,G_t$ of the decomposition, equivalently the part of the execution of
Algorithm~\ref{alg:one} completed once $t$ of the $n$ subgraphs have been
processed. We let $b(t)$ and $p(t)$ denote the number of barren and of
productive subgraphs in it, and $\mathrm{out}(t)$ the number of cliques output
while processing them. Note $p(t) \le \mathrm{out}(t)$, since a productive
subgraph emits at least one clique. The results of this section are stated for
every $t$, and so hold at every point of the execution.

\begin{lemma}\label{lem:root}
Let $G_j$ be barren. Then there is $l < j$ such that
$v_j \in \Nc(v_l) \cap V_l$ and $G_l$ is productive.
\end{lemma}

\begin{proof}
Let $K$ be any maximal clique of $G_j$; it exists, and contains $v_j$. As $G_j$
is barren, $K$ is rejected, hence not maximal in $G$, so by
\Cref{lem:rejection} there is a maximal clique $C$ of $G$ which is an induced
subgraph of some $G_l$ with $l<j$ and which strictly contains $K$. Then
\[
  v_j \;\in\; K \;\subseteq\; C \;\subseteq\; V(G_l) \;=\; \Nc[v_l]\cap V_l ,
\]
and $v_j \ne v_l$ because $l < j$, so $v_j \in \Nc(v_l)\cap V_l$. Finally $C$ is
a maximal clique of $G$ contained in $G_l$, so it is a maximal clique of $G_l$;
by \Cref{lem:exactlyone} it is contained in no other subgraph of the family, so
Algorithm~\ref{alg:one} emits $C$ while processing $G_l$, which is therefore
productive.
\end{proof}

For each barren $G_j$ fix one such $l$ and call $v_l$ the \emph{root} of $j$,
written $\rho(j)$.

\begin{theorem}[prefix charging]\label{thm:charging}
For every $t \in [n]$, $\;b(t) \le k \cdot p(t)$.
\end{theorem}

\begin{proof}
Let $B \subseteq [t]$ be the set of barren indices in the prefix and let
$R = \rho(B)$ be the set of roots used. By \Cref{lem:root} every $v_l \in R$
indexes a productive subgraph, and $l < j \le t$, so $R$ is a set of productive
subgraphs inside the prefix; hence $|R| \le p(t)$.

Fix $v_l \in R$. Every $j \in B$ with $\rho(j) = v_l$ satisfies
$v_j \in \Nc(v_l) \cap V_l$ by \Cref{lem:root}, and distinct $j$ give distinct
vertices $v_j$. Therefore
\[
  |\rho^{-1}(v_l)| \;\le\; |\Nc(v_l)\cap V_l| \;=\; d_l \;\le\; k .
\]
Summing over $R$ gives $b(t) = \sum_{v_l \in R} |\rho^{-1}(v_l)| \le k|R| \le
k\,p(t)$.
\end{proof}

\begin{corollary}\label{cor:processed}
For every $t$, $\;t = b(t)+p(t) \le (k+1)\,p(t) \le (k+1)\,\mathrm{out}(t)$.
\end{corollary}

The construction of \Cref{thm:lower} shows \Cref{thm:charging} is tight in
order: there $b(n) = rk$ and $p(n) = 2r+1$, so $b/p \to k/2$.

We now localise \Cref{lem:five} in the same way.

\begin{lemma}[prefix form of \Cref{lem:five}]\label{lem:prefix5}
Write $\alpha_i = \mathit{max}_i + \mathit{nmax}_i$, where $\mathit{max}_i$
counts the maximal cliques of $G_i$ that are maximal in $G$ and
$\mathit{nmax}_i$ those that are not. Then for every $t \in [n]$,
\[
  \sum_{i \le t}\mathit{max}_i = \mathrm{out}(t),
  \qquad
  \sum_{i \le t}\mathit{nmax}_i \;\le\; (q-1)\,\mathrm{out}(t-1),
\]
and consequently $\sum_{i \le t} \alpha_i \le q \cdot \mathrm{out}(t)$.
\end{lemma}

\begin{proof}
By \Cref{lem:exactlyone} each maximal clique of $G$ is maximal in exactly one
subgraph of the family, and Algorithm~\ref{alg:one} outputs it there, so
$\sum_{i \le t}\mathit{max}_i = \mathrm{out}(t)$.

For the second sum, let $K$ be counted by $\mathit{nmax}_i$ with $i \le t$. By
\Cref{lem:rejection} there is a maximal clique $C$ of $G$, contained in some
$G_l$ with $l<i\le t$, strictly containing $K$; by \Cref{lem:suffix},
$\word(K)$ is a proper suffix of $\word(C)$. As in \Cref{lem:root}, $C$ is
emitted while processing $G_l$. Since $l < i \le t$ we have $l \le t-1$, so $C$
is counted by $\mathrm{out}(t-1)$: every rejection occurring in the prefix is
witnessed by a clique output \emph{strictly before} the subgraph in which the
rejection occurs. A word of length at most $q$ has at most $q-1$ proper
suffixes, and by \Cref{lem:unique} each such $K$ is maximal in exactly one
subgraph of the family, so distinct pairs $(K,i)$ give distinct suffixes. Hence
$\sum_{i\le t}\mathit{nmax}_i \le (q-1)\,\mathrm{out}(t-1)$. Adding the two sums
and using $\mathrm{out}(t-1)\le\mathrm{out}(t)$ gives the last claim.
\end{proof}

\section{Polynomial delay}\label{sec:delay}

Throughout, $k$ is the degeneracy of the input graph, computed during the
preprocessing. It is not a universal constant but a parameter of the instance,
and a bound that depends on $k$ alone is one in which $n$, $m$ and $\alpha$ do
not occur.

We first recall the output queue method of Uno, in a form which does not refer
to graphs. We then divide the execution of Algorithm~\ref{alg:one} into steps
and show, with the results of \Cref{sec:charging}, that the method applies.

\subparagraph*{The output queue.}
The idea is the following. Suppose that an algorithm produces its solutions
irregularly, but that at every moment it has already produced many solutions
compared to the time it has spent. Instead of writing a solution as soon as it
is produced, we put it in a queue, that is, a list from which the solutions
leave in the order in which they entered. We then write out the solutions of
the queue one by one, at regular intervals.

\begin{proposition}[output queue~\cite{Uno03}]\label{prop:queue}
Let $\mathcal{B}$ be an algorithm which produces solutions one by one, and whose
execution is divided into steps, each producing at most one solution. For every
$u$, let $\mathrm{found}(u)$ be the number of solutions produced during the
first $u$ steps. Let $D$ be such that a step, together with the time needed to
put one solution in a queue, to remove one from it and to write it out, takes
time at most $D$. Suppose that there is an integer $\kappa \ge 1$ such that
\[
  u \;\le\; \kappa\,\mathrm{found}(u) + 1 \qquad\text{for every } u.
\]
Then there is an algorithm which outputs the same solutions as $\mathcal{B}$, in
the same order, with delay at most $(\kappa+1)D$. Moreover, it terminates at
most $\kappa D$ time after its last output.
\end{proposition}

\begin{proof}
The new algorithm executes $\mathcal{B}$, but puts each solution in a queue
instead of writing it out. Let $R(u) = \lfloor (u-1)/\kappa\rfloor$. After each
step $u$, it writes out solutions from the queue until $R(u)$ solutions have
been written in total. When $\mathcal{B}$ ends, it writes out all the solutions
which remain in the queue. Since $\kappa \ge 1$, the number $R(u)$ increases by
at most one at each step, thus at most one solution is written per step.

\emph{The solutions and their order.} The solutions leave the queue in the order
in which $\mathcal{B}$ produced them, and the queue is emptied at the end. Thus
the output is the same as the one of $\mathcal{B}$, in the same order.

\emph{The queue is never empty when a solution must be written.} After step $u$,
the algorithm must have written $R(u)$ solutions in total. This is possible if
at least $R(u)$ solutions have been produced. By hypothesis,
\[
  \mathrm{found}(u) \;\ge\; \frac{u-1}{\kappa} \;\ge\;
  \Bigl\lfloor \frac{u-1}{\kappa} \Bigr\rfloor \;=\; R(u).
\]
Observe that this must be true after every step, which is why the hypothesis is
needed for every $u$ and not only at the end of the execution.

\emph{The delay.} The number $R(u)$ increases exactly at the steps
$\kappa+1,\, 2\kappa+1,\, 3\kappa+1,\dots$ The first solution is thus written
after at most $\kappa+1$ steps, that is after time at most $(\kappa+1)D$. Two
consecutive solutions written during the execution of $\mathcal{B}$ are
separated by $\kappa$ steps, that is by time at most $\kappa D$. When
$\mathcal{B}$ ends, fewer than $\kappa$ steps have been executed since the last
solution was written, or at most $\kappa$ if none was, and the remaining
solutions are then written one after the other, each in time at most $D$. Thus
the delay is at most $(\kappa+1)D$.

\emph{Termination.} If solutions remain in the queue when $\mathcal{B}$ ends,
the algorithm terminates as soon as the last of them is written. Otherwise the
last output took place fewer than $\kappa$ steps before the end, that is at most
$\kappa D$ time before it.
\end{proof}

\subparagraph*{Steps.}
We now divide the execution of Algorithm~\ref{alg:one} into steps. We say that
$\mathcal{A}$ is \emph{resumable} if it produces the maximal cliques of its input
one at a time, in time at most $f_{\mathcal{A}}$ each, and can be suspended after
any one of them and resumed later. The time $\mathcal{A}$ needs to stop after its
last clique is counted with that clique. We assume from here on that
$\mathcal{A}$ is resumable. Every polynomial-delay algorithm has this property.

A step is then one of the following:
\begin{itemize}
\item the setup of $\mathcal{A}$ on one subgraph $G_i$,
\item the production by $\mathcal{A}$ of one maximal clique $K$ of $G_i$,
  followed by its treatment by Algorithm~\ref{alg:one}: the vertices of $K$ are
  ordered, $\word(K)$ is searched in $T$, and if $K$ is not rejected the proper
  suffixes of $\word(K)$ are inserted in $T$.
\end{itemize}
Putting a clique in a queue, removing it and writing it out takes $O(q)$ time.
Thus, by the analysis which gives \eqref{eq:cost}, a step together with these
operations takes time at most
\begin{equation}\label{eq:gran}
  D(k) \;=\; \max\bigl(s_{\mathcal{A}}(k+1),\; f_{\mathcal{A}}(k+1)\bigr) + c'\,q^2\log(k+1)
\end{equation}
for some constant $c'$. Since $q \le k+1$, this is bounded by a function of $k$
alone, and it is polynomial in $k$ as soon as $\mathcal{A}$ has polynomial setup
time and delay.

For every $u$, let $\mathrm{found}(u)$ be the number of maximal cliques of $G$
which Algorithm~\ref{alg:one} has found, that is, produced and not rejected,
during its first $u$ steps. Recall that $\mathrm{out}(t)$ counts the cliques
output while processing the first $t$ subgraphs. The two functions count the
same cliques, but $\mathrm{found}$ takes a number of steps and $\mathrm{out}$ a
number of subgraphs.

\begin{lemma}[uniform step counting]\label{lem:uniform}
For every $u$, $\;u \le (2k+2)\,\mathrm{found}(u) + 1$.
\end{lemma}

\begin{proof}
Let $G_i$ be the subgraph to which the $u$-th step belongs. Suppose that after
this step $j$ maximal cliques of $G_i$ have been produced, of which $\nu$ were
found to be maximal in $G$ and $j-\nu$ were rejected. Then
$\mathrm{found}(u) = \mathrm{out}(i-1) + \nu$, with $\mathrm{out}(0) = 0$. The
first $u$ steps consist of $i$ setups, one for each of $G_1,\dots,G_i$, and of
one step for each clique produced. With the notation of \Cref{lem:prefix5},
\[
  u \;=\; \underbrace{i\vphantom{\Bigl(}}_{\text{setups}}
    \;+\; \underbrace{\Bigl(\textstyle\sum_{l<i}\mathit{max}_l + \nu\Bigr)}_{\text{found}}
    \;+\; \underbrace{\Bigl(\textstyle\sum_{l<i}\mathit{nmax}_l + (j-\nu)\Bigr)}_{\text{rejected}} .
\]
We bound the three terms separately.

First, by \Cref{cor:processed} applied to the first $i-1$ subgraphs, we have
$i-1 \le (k+1)\,\mathrm{out}(i-1)$. Thus $i \le (k+1)\,\mathrm{found}(u) + 1$.

Second, by \Cref{lem:prefix5} we have
$\sum_{l<i}\mathit{max}_l = \mathrm{out}(i-1)$. Thus the second term is exactly
$\mathrm{found}(u)$.

Third, the last term counts rejections which all take place in $G_1,\dots,G_i$.
There are at most $\sum_{l\le i}\mathit{nmax}_l$ of them, and by
\Cref{lem:prefix5} applied to the first $i$ subgraphs this is at most
$(q-1)\,\mathrm{out}(i-1)$. Since $q \le k+1$, the third term is at most
$k\,\mathrm{found}(u)$. Observe that we need here the bound with
$\mathrm{out}(i-1)$ and not only with $\mathrm{out}(i)$. Indeed,
$\mathrm{out}(i)$ also counts the cliques which will be found in $G_i$ after
step $u$, and these are not counted in $\mathrm{found}(u)$.

Adding the three bounds gives
\[
  u \;\le\; (k+1)\,\mathrm{found}(u) + 1 + \mathrm{found}(u) + k\,\mathrm{found}(u)
  \;=\; (2k+2)\,\mathrm{found}(u)+1. \qedhere
\]
\end{proof}

The same argument can be made with time instead of steps. Summing
\eqref{eq:cost} over the first $t$ subgraphs and applying \Cref{cor:processed}
and \Cref{lem:prefix5}, the time spent on $G_1,\dots,G_t$ is at most
$\Lambda(k)\,\mathrm{out}(t)$, where
\[
  \Lambda(k) \;=\; (k+1)s_{\mathcal{A}}(k+1)
    \;+\; (k+1)\bigl(f_{\mathcal{A}}(k+1) + c(k+1)^2\log(k+1)\bigr).
\]
Thus $\Lambda(k)$ bounds the amortized time per clique of
Algorithm~\ref{alg:one}, with the setups included. We use it in
\Cref{sec:space}.

\subparagraph*{The main result.}
We can now state our main theorem.

\begin{theorem}\label{thm:delay}
Let $G$ be a $k$-degenerate graph with $n$ vertices and $m$ edges, let $\alpha$
be its number of maximal cliques and $q$ its maximum clique size. Let
$\mathcal{A}$ be a resumable algorithm which enumerates the maximal cliques of a
graph with $N$ vertices with setup time $s_{\mathcal{A}}(N)$ and time
$f_{\mathcal{A}}(N)$ per clique. Then, after a preprocessing in time $O(n+m)$,
all the maximal cliques of $G$ can be enumerated, each exactly once, with delay
\[
  O\Bigl(k\,\bigl(s_{\mathcal{A}}(k+1) + f_{\mathcal{A}}(k+1)
  + q^2\log(k+1)\bigr)\Bigr).
\]
The space used, in addition to the graph and to the space of $\mathcal{A}$ on a
graph with $k+1$ vertices, is $O(\alpha q)$.
\end{theorem}

\begin{proof}
Compute any degeneracy ordering of $G$ and the degenerate adjacency lists during
the preprocessing. Algorithm~\ref{alg:one} then finds every maximal clique of
$G$ exactly once. By \Cref{lem:uniform}, its execution divided into steps as
above satisfies the hypothesis of \Cref{prop:queue} with $\kappa = 2k+2$ and
$D = D(k)$. This proposition gives an algorithm with delay at most
$(\kappa+1)D(k) = (2k+3)D(k)$, and the claimed bound follows from
\eqref{eq:gran}. For the space, the tree $T$ takes $O(\alpha q)$ by
\Cref{prop:lookup}, and the queue contains at most $\alpha$ cliques of at most
$q$ vertices each.
\end{proof}

\begin{remark}\label{rem:granularity}
It is important that a clique can be output in the middle of the processing of a
subgraph. Suppose that we could only output cliques between two subgraphs, for
instance because $\mathcal{A}$ is not resumable. A step would then be the
processing of a whole subgraph, whose cost is only bounded by $W(k)$. This is
exponential in $k$ however fast $\mathcal{A}$ is, since a single subgraph may
have $3^{(k+1)/3}$ maximal cliques.
\end{remark}

\begin{corollary}\label{cor:poly}
After a preprocessing in time $O(n+m)$, the maximal cliques of a $k$-degenerate
graph with $n$ vertices and $m$ edges can be enumerated with delay
$O(k^{3.37})$, using $O(\alpha q)$ space in addition to the graph. In particular
the delay is polynomial in $k$ and does not depend on $n$, $m$ or $\alpha$.
\end{corollary}

\begin{proof}
We use for $\mathcal{A}$ the reverse search algorithm of Makino and
Uno~\cite{MU04} based on matrix multiplication. On a graph with $N$ vertices its
setup time is $O(N^2)$, its delay is $O(N^{2.37})$ and its space is $O(N^2)$.
With $N = k+1$, and since $q^2\log(k+1) = O(k^2\log(k+1))$, we get
$D(k) = O(k^{2.37})$. \Cref{thm:delay} then gives delay $O(k^{3.37})$. The space
of $\mathcal{A}$ is $O(k^2)$. This is at most the space of the graph, up to a
constant factor: a $k$-degenerate graph has a subgraph of minimum degree at
least $k$, which has at least $k(k+1)/2$ edges.
\end{proof}

The variant of~\cite{MU04} which does not use matrix multiplication has delay
$O(\Delta_N^4)$ on a graph with $N$ vertices and maximum degree $\Delta_N$. It
gives in the same way $D(k) = O(k^4)$ and delay $O(k^5)$.

In the terminology of parameterized enumeration~\cite{CMMSV17}, the class
$\mathsf{DelayFPT}$ collects the problems enumerable with delay
$h(k)\,\mathrm{poly}(|I|)$. \Cref{cor:poly} is stronger on both counts: the
delay is polynomial in the parameter and carries no factor in the input size at
all.

\section{Space and delay}\label{sec:space}

The queue of \Cref{thm:delay} can hold $\Theta(\alpha)$ cliques, since on the
family of \Cref{thm:lower} the $r$ root subgraphs all emit before the barren run
begins, so the modification costs $O(\alpha q)$ space. Algorithm~1
of~\cite{Man19} already spends $O(\alpha q)$ on its generalized suffix tree, so
the queue does not increase its space asymptotically. This space is nevertheless
the main limitation of the result: $\alpha$ can be as large as
$(n-k)3^{k/3}$~\cite{ELS10}, which is exponential in $k$.

Algorithm~2 of~\cite{Man19} replaces the suffix tree by a test that scans, for
each clique $K$ found in $G_i$, the neighbours of $v_i$ of rank lower than $i$,
looking for one adjacent to all of $K$. That reduces the space to $O(g(k+1))$,
the space needed to enumerate maximal cliques in a graph of order $k+1$, but it
cannot be buffered, since the queue is what costs $O(\alpha q)$. Its amortized
cost per clique, which we write $\Lambda'$, is moreover not bounded in $k$
alone: a vertex of low rank may
still have up to $\Delta$ neighbours of lower rank, the degeneracy bounding only
the neighbours of \emph{higher} rank, so the test scans $O(\Delta)$ candidates,
each at the cost of $q$ adjacency queries taking $O(k)$ time apiece
by~\cite[Corollary 1]{Man19}. Hence
\[
  \Lambda'(k,\Delta) \;=\; O\bigl(\Lambda(k) + \Delta\,q^2k\bigr),
\]
which depends on the degeneracy and the maximum degree, as stated
in~\cite{Man19}.

Both algorithms can instead be regularised by the geometric scheme of Capelli
and Strozecki~\cite{CS26}, which converts amortized delay $p$ and space $s$ into
worst-case delay $O(p\log\alpha)$ and space $O(s\log\alpha)$; both are
deterministic scans and so may be simulated and forked as that scheme requires.
Applied to Algorithm~1 this gives delay $O(\Lambda(k)\log\alpha)$ in space
$O(\alpha q\log\alpha)$, and applied to Algorithm~2, delay
$O(\Lambda'(k,\Delta)\log\alpha)$ in space $O(\mathrm{poly}(k)\log\alpha)$.
Neither is bounded in the degeneracy alone, at any space. The scheme also
reorders the output, which \Cref{thm:delay} does not, and this opposition is
forced: \cite[Theorem 13 of the long version]{CS26} shows that an
order-preserving scheme cannot have both its delay and its space polynomial in
the size of one solution. The $O(\alpha q)$ space of \Cref{thm:delay} is the
price of preserving the order at delay $\mathrm{poly}(k)$.

Whether that price is unavoidable for the problem we state as a conjecture.

\begin{conjecture}\label{conj:space}
No algorithm enumerates the maximal cliques of a $k$-degenerate graph with delay
bounded by a function of $k$ alone using $O(\mathrm{poly}(k))$ space, beyond
that needed to store the graph.
\end{conjecture}

\section{Concluding remarks}\label{sec:conclusion}

The decomposition of~\cite{Man19} turns the cost per clique of an
output-sensitive algorithm from a function of $n$ and $m$ into a function of the
degeneracy alone. \Cref{thm:delay} shows that the same is true of its delay,
once the output is buffered. What makes the buffering legitimate is that the
amortization behind that cost is available at every point of the execution and
not only at its end, which is the content of \Cref{thm:charging} and
\Cref{lem:prefix5}; and \Cref{thm:lower} shows that some such argument is
needed, since without buffering the delay really is $\Theta(\alpha q)$.

The delay bound of \Cref{thm:delay} is a bound for Algorithm~1
of~\cite{Man19}. It does not transfer to Algorithm~2 of the same paper, whose
maximality test is expensive for reasons that have nothing to do with the
decomposition, and in particular nothing to do with the length of barren runs.
Let $G$ be the star with centre $c$ and leaves
$\ell_1,\dots,\ell_D,x$, of degeneracy $1$, and let
$\sigma = \ell_1,\dots,\ell_D,c,x$. This is a legitimate smallest-degree-first
ordering: each $\ell_i$ has degree $1$ when it is removed, and once they are all
gone $c$ and $x$ form an edge and have degree $1$ in turn. Every subgraph but
the last is productive, since $G_{\ell_i} = G[\{\ell_i,c\}]$ and
$G_c = G[\{c,x\}]$ each emit an edge of the star and only $G_x$ is barren, as a
termination tail, so there is no barren run whatever. Yet at $G_c$ the test of Algorithm~2
must scan all $D$ lower-ranked neighbours of $c$ before concluding that none of
them extends $\{c,x\}$, and the delay there is $\Omega(\Delta)$ with $k = 1$.
Removing the $\Delta$ of $\Lambda'(k,\Delta)$ would need a different test.

Three questions remain. First, the queue costs $O(\alpha q)$ space, and
\Cref{conj:space} asks whether a delay bounded in the degeneracy alone can be
had in $\mathrm{poly}(k)$ space at all. Second, \Cref{thm:lower} chooses its
degeneracy ordering adversarially, and we do not know whether the
smallest-degree-first ordering of~\cite{BZ03}, which is the one implementations
use, admits barren runs of unbounded length. Third, \Cref{cor:poly} is stated
for the inner algorithm of~\cite{MU04}, though any subroutine with
$\mathrm{poly}(k)$ setup and delay on graphs of order $k+1$ would serve, and it
would be worth knowing how small the constants of \Cref{thm:delay} and of $D(k)$
can be made in practice.


\begin{thebibliography}{99}

\bibitem{BZ03} V.~Batagelj and M.~Zaver\v{s}nik.
An $O(m)$ algorithm for cores decomposition of networks.
\emph{CoRR}, cs.DS/0310049, 2003.

\bibitem{BK73} C.~Bron and J.~Kerbosch.
Algorithm 457: finding all cliques of an undirected graph.
\emph{Communications of the ACM}, 16(9):575--577, 1973.

\bibitem{CN85} N.~Chiba and T.~Nishizeki.
Arboricity and subgraph listing algorithms.
\emph{SIAM Journal on Computing}, 14(1):210--223, 1985.

\bibitem{CYQ13} L.~Chang, J.~X.~Yu and L.~Qin.
Fast maximal cliques enumeration in sparse graphs.
\emph{Algorithmica}, 66(1):173--186, 2013.

\bibitem{CGMV16} A.~Conte, R.~Grossi, A.~Marino and L.~Versari.
Sublinear-space bounded-delay enumeration for massive network analytics:
maximal cliques.
In \emph{ICALP 2016}, pages 148:1--148:15.

\bibitem{CS26} F.~Capelli and Y.~Strozecki.
From amortized to worst case delay in enumeration algorithms.
\emph{Computational Complexity}, 35(2), article 6, 2026.
Conference version: \emph{Geometric amortization of enumeration algorithms},
STACS 2023, pages 18:1--18:22. Theorem numbers cited above are those of the long
version, arXiv:2108.10208v2, whose numbering differs from the journal's.

\bibitem{CR18} M.~Comin and R.~Rizzi.
An improved upper bound on maximal clique listing via rectangular fast matrix
multiplication.
\emph{Algorithmica}, 80(12):3525--3562, 2018.

\bibitem{CKPSV19} N.~Creignou, M.~Kr\"oll, R.~Pichler, S.~Skritek and H.~Vollmer.
A complexity theory for hard enumeration problems.
\emph{Discrete Applied Mathematics}, 268:191--209, 2019.

\bibitem{CMMSV17} N.~Creignou, A.~Meier, J.-S.~M\"uller, J.~Schmidt and
H.~Vollmer.
Paradigms for parameterized enumeration.
\emph{Theory of Computing Systems}, 60(4):737--758, 2017.

\bibitem{ELS10} D.~Eppstein, M.~L\"offler and D.~Strash.
Listing all maximal cliques in sparse graphs in near-optimal time.
In \emph{ISAAC 2010}, pages 403--414. Springer.

\bibitem{ELS13} D.~Eppstein, M.~L\"offler and D.~Strash.
Listing all maximal cliques in large sparse real-world graphs.
\emph{ACM Journal of Experimental Algorithmics}, 18, article 3.1, 2013.

\bibitem{JYP88} D.~S.~Johnson, M.~Yannakakis and C.~H.~Papadimitriou.
On generating all maximal independent sets.
\emph{Information Processing Letters}, 27(3):119--123, 1988.

\bibitem{MU04} K.~Makino and T.~Uno.
New algorithms for enumerating all maximal cliques.
In \emph{SWAT 2004}, pages 260--272. Springer.

\bibitem{Man19} G.~Manoussakis.
A new decomposition technique for maximal clique enumeration for sparse graphs.
\emph{Theoretical Computer Science}, 770:25--33, 2019.

\bibitem{Man17} G.~Manoussakis.
An output sensitive algorithm for maximal clique enumeration in sparse graphs.
In \emph{IPEC 2017}, pages 27:1--27:8.

\bibitem{MM65} J.~W.~Moon and L.~Moser.
On cliques in graphs.
\emph{Israel Journal of Mathematics}, 3(1):23--28, 1965.

\bibitem{Seg13} L.~Segoufin.
Enumerating with constant delay the answers to a query.
In \emph{ICDT 2013}, pages 10--20.

\bibitem{TIAS77} S.~Tsukiyama, M.~Ide, H.~Ariyoshi and I.~Shirakawa.
A new algorithm for generating all the maximal independent sets.
\emph{SIAM Journal on Computing}, 6(3):505--517, 1977.

\bibitem{TTT06} E.~Tomita, A.~Tanaka and H.~Takahashi.
The worst-case time complexity for generating all maximal cliques and
computational experiments.
\emph{Theoretical Computer Science}, 363(1):28--42, 2006.

\bibitem{Uno03} T.~Uno.
Two general methods to reduce delay and change of enumeration algorithms.
Technical Report NII-2003-004E, National Institute of Informatics, 2003.

\end{thebibliography}
\end{document}